\documentclass[11pt,a4paper]{article}
\usepackage[margin=23mm]{geometry}
\usepackage[T1]{fontenc}
\usepackage{amsmath,amssymb,amsthm,bm,microtype}
\newtheorem{theorem}{Theorem}
\newtheorem{corollary}{Corollary}
\newcommand{\rms}[1]{\lVert #1\rVert_{\mathrm{rms}}}
\usepackage{graphicx}
\usepackage{subcaption}
\newcommand{\BG}[1]{B_{G_{#1}}}
\newcommand{\eh}{e_h}
\usepackage[hidelinks]{hyperref}
\newcommand{\U}{\bm u}
\newcommand{\X}{\bm x}
\newcommand{\W}{\bm w}
\newcommand{\F}{\bm f}
\newcommand{\V}{\bm v}
\newcommand{\dd}{\,\mathrm d}
\newcommand{\T}{^{\mathsf T}}
\newcommand{\Sg}{\mathcal S_g}
\newcommand{\Rey}{\mathit{Re}}
\newcommand{\doi}[1]{\href{https://doi.org/#1}{doi: #1}}
\title{Generalized spatial symmetry invariance of Navier--Stokes turbulence and a quantitative lower bound on numerical errors}
\author{Shijun Liao\\
State Key Lab of Ocean Engineering, Shanghai 200240, China\\
School of Ocean and Civil Engineering, Shanghai Jiaotong University, China\\
Email address: sjliao@sjtu.edu.cn} 
\date{\today}

\begin{document}
\maketitle
\begin{abstract}
In 2026  Liao   proved the so-called spatial symmetry invariance theorem (SSIT) of three-dimensional deterministic incompressible Navier-Stokes (NS) equations (J. Fluid Mech. 1045:A32, 2026): under certain circumstances such as periodic boundary condition, spatially symmetric initial flow, steady-state external force that has the same spatial symmetry as the initial flow, if solution exists and is analytic  with a positive radius of convergence of Taylor series  at every time, then the exact solution of NS equations permanently maintains the same spatial symmetry as the initial flow, forever.  In this paper we extend this SSIT in more general cases  and use it to quantify errors in direct numerical simulation (DNS). First, the generalized SSIT covers rigid motions compatible with the domain, periodic identifications and wall velocities, and its proof does not require solution analyticity and steady-state of external force.   Second, the root-mean-square distance of a computed velocity field from its average over a finite symmetry group gives a rigorous lower bound on the instantaneous velocity error.  Only numerical simulation itself is needed to compute the bound. The generalized SSIT provides us a rigorous  lower  bound  to  check the error magnitude of DNS of NS turbulence under certain circumstances. 
\end{abstract}

\section{Introduction}

Numerical results given by direct numerical simulation (DNS) of deterministic Navier-Stokes (NS) equations are widely regarded as ``benchmark solution'' of NS turbulence when Reynolds number $Re$ is large enough \cite{Orszag1970JFM, Rogallo1981NASA, She1990Nature}.  These ``benchmark solutions'' are widely used to verify numerical results given by large eddy simulation (LES), RANS, new turbulence models and experimental results. However, exact spatiotemporal trajectories of turbulent flows are unknown, but there exist no mathematical theorems to rigorously guarantee the  correctness of these ``benchmark solution'' in spatiotemporal trajectory and statistics.     

In 2026 Liao \cite{Liao2026JFM}  proved the so-called spatial symmetry invariance theorem (SSIT) of three-dimensional deterministic incompressible NS equations: under certain circumstances such as periodic boundary condition, spatially symmetric initial flow, steady-state external force that has the same spatial symmetry as the initial flow, if solution exists and is analytic  with a positive radius of convergence of Taylor series  at every time, then the exact solution of NS equations (for arbitrary Reynolds number $Re > 0$) permanently maintains the same spatial symmetry as the initial flow, forever.  The SSIT provides a mathematical rule to rigorously verify the correctness of DNS of NS turbulence under certain circumstances. It was found that, under certain circumstances  when SSIT holds,  spatiotemporal trajectories given by DNS indeed quickly lose spatial symmetry, thus they violate the SSIT and even the corresponding statistical results are wrong, as illustrated by Qin \& Liao~\cite{Qin2025PoF}.           

Can this SSIT be further generalized for wall boundary condition and time-dependent external force without the assumption of  time analyticity of solution? 

The answer is positive.  In this paper,  we make two new contributions. First, we establish a generalized SSIT for classical flows with compatible rigid motions, time-dependent external forcing,  and mixed periodic and wall conditions. The proof requires no time analyticity. Second, when the generalized SSIT holds, we turn symmetry loss into a quantitative lower bound on instantaneous DNS error, which can be easily used to directly check numerical errors of DNS of NS turbulence under certain circumstances.   

\section{Generalized spatial symmetry invariance theorem}

Let $d\in\{2,3\}$ and let $\Omega\subset\mathbb R^d$ be a bounded, connected Lipschitz domain with piecewise smooth boundary. Pairs of faces may be identified periodically.
For a time-independent rigid motion $g$ mapping the identified domain bijectively onto itself and preserving periodic pairings, write
\[
 g\X=Q_g\X+\bm b_g,\qquad Q_g\T Q_g = I,\qquad
 (\Sg\bm a)(\X)=Q_g\T\bm a(g\X).
\]
Here $\bm b_g$ is a translation vector and $Q_g$ is a matrix. The operator $\Sg$ acts only on the spatial variable.
For $\bm a\in L^2(\Omega;\mathbb R^d)$ we use the root mean square (RMS) norm
\[
 \rms{\bm a}^2=\frac{1}{|\Omega|}\int_\Omega|\bm a(\X)|^2\dd\X,
\]
where $|\Omega|$ denotes area or volume.

\begin{theorem}[Generalized spatial symmetry invariance theorem]\label{thm:inv}
Consider the incompressible Navier--Stokes equations
\begin{equation}\label{ns}
 \partial_t\U+(\U\cdot\nabla)\U=-\nabla p+\frac{1}{\Rey}\Delta\U+\F,\qquad
 \nabla\cdot\U=0,\qquad \U(\X,0)=\U_0(\X),
\end{equation}
where $\Rey>0$ is the Reynolds number. Velocity $\U$ and pressure $p$ are periodic in the identified directions. On the remaining walls $\Gamma_w$, prescribe a tangential velocity $\U=\bm b_w$ with $\bm b_w\cdot\bm n=0$. The wall geometry is fixed.
Assume that $g\Gamma_w=\Gamma_w$. Suppose the initial velocity, wall velocity and body force satisfy
\begin{equation}\label{data}
 \U_0(g\X)=Q_g\U_0(\X),\quad
 \bm b_w(g\X,t)=Q_g\bm b_w(\X,t),\quad
 \F(g\X,t)=Q_g\F(\X,t).
\end{equation}
Let $(\U,p)$ be a classical solution for $0<t\le T$, with $\U$ continuous on $\overline\Omega\times[0,T]$. For $t>0$ assume that the first time derivative and second spatial derivatives of velocity and the pressure gradient are continuous up to the walls. Then 
\begin{equation}\label{result}
 \boxed{\U(g\X,t)=Q_g\U(\X,t),\qquad
 p(g\X,t)=p(\X,t),\qquad0<t\le T.}
\end{equation}
For $t>0$, the three-dimensional vorticity vector and the two-dimensional scalar vorticity satisfy, respectively,
\begin{equation}\label{curl}
 \boxed{
  \bm\omega(g\X,t)=(\det Q_g)Q_g\bm\omega(\X,t),\qquad
 \omega(g\X,t)=(\det Q_g)\omega(\X,t).
 }
\end{equation}

\end{theorem}

\begin{proof}
Set $\bm y=g\X$, $\V(\X,t)=(\Sg\U)(\X,t)=Q_g\T\U(\bm y,t)$ and $\widetilde p(\X,t)=p(\bm y,t)$.
With $(\nabla\U)_{ij}=\partial_j u_i$, the chain rule and $Q_gQ_g\T=I$ give
\begin{eqnarray}
 \nabla_{\X}\V&=&Q_g\T(\nabla_{\bm y}\U)Q_g,\qquad
 \nabla_{\X}\widetilde p=Q_g\T\nabla_{\bm y}p,\qquad
 \Delta_{\X}\V=Q_g\T\Delta_{\bm y}\U, \nonumber\\
 (\V\cdot\nabla_{\X})\V
 &=&Q_g\T(\nabla_{\bm y}\U)Q_gQ_g\T\U
 =Q_g\T[(\U\cdot\nabla_{\bm y})\U].
\end{eqnarray}
Taking the trace yields $\nabla\cdot\V=0$. By \eqref{data}, $\V$ satisfies the same equations, initial data and boundary conditions as $\U$. Set $\W=\V-\U$ and $q=\widetilde p-p$. Subtraction gives
\begin{equation} \label{eq:w}
 \partial_t\W+(\V\cdot\nabla)\W+(\W\cdot\nabla)\U=-\nabla q+\frac{1}{\Rey}\Delta\W.
\end{equation}
Let $E(t)=\tfrac12\int_\Omega|\W|^2\dd\X$. Take the scalar product with $\W$ and integrate. Incompressibility eliminates the transport and pressure terms. Boundary integrals cancel on paired periodic faces and vanish on the walls because $\W=\bm0$. Integration by parts gives
\begin{eqnarray}
 E'(t)&=& -\int_\Omega w_iw_j\partial_j u_i\dd\X-\frac{1}{\Rey}\int_\Omega|\nabla\W|^2\dd\X \nonumber \\
 &=&\;\; \int_\Omega\left(u_iw_j\partial_jw_i-\frac{1}{\Rey} |\nabla\W|^2\right)\dd\X
 \leq \frac{\Rey M^2}{2}E(t),
\end{eqnarray}
where repeated indices are summed and 
$
M=\max_{\overline\Omega\times[0,T]}|\U|.
$
The last step uses \[ ax-x^2/\Rey\le a^2 \Rey/4\] with $a=M|\W|$ and $x=|\nabla\W|$.

Thus $E(t)e^{-\Rey M^2t/2}$ is non-increasing. Continuity and $E(0)=0$ imply $\W=0$.
Hence $\nabla q=0$. Connectedness makes $q$ spatially constant, and volume preservation gives $\int_\Omega q\dd\X=0$, so $q=0$. Taking the antisymmetric part of $\nabla\U(g\X,t)=Q_g(\nabla\U)(\X,t)Q_g\T$ gives \eqref{curl} by the identity $(Q_g\bm a)\times(Q_g\bm c)=(\det Q_g)Q_g(\bm a\times\bm c)$ in three dimensions and the scalar curl transformation in two dimensions.
\end{proof}

Note that, for a global classical solution, $T\in(0,+\infty)$ is arbitrary. The conclusion then holds at every finite time without a uniform speed bound on the entire half-line. This argument neither establishes global regularity nor requires the velocity to be analytic in time.

\section{A quantitative lower bound on numerical error}

Fix a time $t$ and suppress it in the notation. Let $\U$ and $\U_h$ denote the exact and computed velocities in $L^2(\Omega;\mathbb R^d)$.
Theorem~\ref{thm:inv} supplies a sufficient condition for the symmetry assumption below.

\begin{theorem}[RMS error bound]\label{thm:bound}

Let $G$ be a finite group of rigid motions as above, with $N=|G|$ the total  number of the spatial symmetries. Assume that
$\Sg\U=\U$ for every $g\in G$. Let
\begin{equation}
 \V_g=\Sg\U_h,\qquad
 \overline{\V}=P_G\U_h=\frac1N\sum_{g\in G}\V_g,\qquad
 D_g=\rms{\V_g-\U_h}.
\end{equation}
Then the RMS velocity error $e_h=\rms{\U_h-\U}$ satisfies
\begin{equation}\label{Theorem2}
 \boxed{\displaystyle
 e_h\ \ge\ B_G:=\rms{\U_h-\overline{\V}}
 =\left(\frac{1}{2N}\sum_{g\in G}D_g^2\right)^{1/2}
 \ \ge\ \frac12\max_{g\in G}D_g .}
\end{equation}
\end{theorem}

\begin{proof}
The key observation is that the mean field $\overline{\V}$ has every symmetry in $G$.
Indeed, applying any transformation $\mathcal S_k$ to the average merely reorders
its terms, since $\mathcal S_k\V_g=\V_{gk}$ and $gk$ runs through $G$ exactly once
as $g$ does. Moreover, rigid motions preserve lengths and volume, so
$\rms{\Sg\bm a}=\rms{\bm a}$ by the substitution $\bm y=g\X$. Hence, for every $g$,
\begin{equation}
 \rms{\V_g-\overline{\V}}
 =\rms{\Sg(\U_h-\overline{\V})}=B_G,\qquad
 \rms{\V_g-\U}=\rms{\Sg(\U_h-\U)}=e_h .
\end{equation}

Now take any velocity field $\bm z$. Write $\V_g- {\bm z} = (\V_g-\overline{\V})+(\overline{\V}-{\bm z})$.
Square and average over $g$ at each point. The cross term vanishes because $\sum_{g\in G}(\V_g-\overline{\V}) = {\bm 0}$. Averaging over $\Omega$ then gives
\begin{equation}
 \frac{1}{N}\sum_{g\in G}\rms{\V_g-{\bm z}}^2
 =\frac{1}{N}\sum_{g\in G}\rms{\V_g-\overline{\V}}^2
    +\rms{\overline{\V}-{\bm z}}^2
 =B_G^2+\rms{\overline{\V}-\bm z}^2 .
 \label{variance}
\end{equation}
Two choices of $\bm z$ give the desired results. With ${\bm z} = \U$, \eqref{variance} yields
\begin{equation}
 e_h^2=B_G^2+\rms{\overline{\V}-\U}^2\ge B_G^2 .
\end{equation}
Equality $e_h=B_G$ holds precisely when $P_G(\U_h-\U)=\bm0$.
With $\bm z=\U_h$, both terms on the right of \eqref{variance} equal $B_G^2$, so
\begin{equation}
 \frac{1}{N}\sum_{g\in G}D_g^2=2B_G^2 .
\end{equation}
Finally, the triangle inequality gives, for every $g\in G$,
\begin{equation}
 D_g\le\rms{\V_g-\overline{\V}}+\rms{\overline{\V}-\U_h}
 =2B_G .
\end{equation}
Taking the maximum over $g$ completes the proof.
\end{proof}

\begin{corollary}[Optimality given symmetry alone]\label{optimal}
The largest lower bound valid for every possible target in $\mathcal H_G$ is
\[
 B_G=\min_{\bm z\in\mathcal H_G}\rms{\U_h-\bm z}.
\]
The unique minimizer is $P_G\U_h$.
\end{corollary}
\begin{proof}
For every such $\bm z$, orthogonality gives
$\rms{\U_h-\bm z}^2=B_G^2+\rms{P_G\U_h-\bm z}^2$.
Taking $\bm z=P_G\U_h$ attains the bound.
\end{proof}
The minimizer need not solve the governing equations. Additional information about the solution may yield a stronger bound.

\begin{corollary}[Gain from additional symmetries]\label{gain}
If $H\subseteq G$ is a subgroup, then
\begin{equation}\label{nested}
 B_G^2=B_H^2+\rms{P_H\U_h-P_G\U_h}^2  \geq B_H^2.
\end{equation}
\end{corollary}
\begin{proof}
Since $\mathcal H_G\subseteq\mathcal H_H$, apply the preceding distance identity for $H$ with $\bm z=P_G\U_h$.
\end{proof}

It should be emphasized that only $\U_h$ is needed to compute $B_G$. Thus, Theorem~2 provides an easy way to rigorously estimate lower bound of RMS velocity error of DNS for NS turbulence under certain circumstances when  Theorem~1 (generalized SSIT)  holds, even if exact solution is unknown, as illustrated below.   

\section{An example}

Using both of clean numerical simulation (CNS) \cite{Liao2009TellusA, Liao2023Book} and traditional DNS separately,  Qin \& Liao~\cite{Qin2025PoF} studied three-dimensional turbulent Kolmogorov flow governed by \eqref{ns} on the periodic unit cube with $\Rey=1211.5$,
$\X=(x,y,z)\T$, and
\[
 \F=\begin{pmatrix}\sin(8\pi z)\\0\\0\end{pmatrix},\qquad
 \U_0(\X)=\begin{pmatrix}
 \tfrac12\cos(2\pi x)\cos(2\pi y)\sin(2\pi z)\\
 \sin(2\pi x)\sin(2\pi y)\sin(2\pi z)\\
 \tfrac12\sin(2\pi x)\cos(2\pi y)\cos(2\pi z)
 \end{pmatrix}.
\]

Both $\U_0$ and $\F$ are invariant under central inversion
$g_{0} \X = {\bm 1}-\X = Q_{g_{0}}\X + \bm c_{0}$, where $Q_{g_{0}}=- I$ and $\bm c_{0} = (1,1,1)\T$. 
Thus Theorem~\ref{thm:inv} gives
\begin{equation}\label{sym3}
\mathcal S_{g_{0}}\U(\X,t)=-\U(\bm 1-\X,t)=\U(\X,t).
\end{equation}
For $G_{2}=\{\mathrm{id},g_{0}\}$, Theorem~\ref{thm:bound} gives
\begin{equation}
 B_{G_{2}}=\tfrac12 D_{g_{0}}=\tfrac12\rms{\U_h(\X,t)+\U_h(\bm 1-\X,t)}.
\end{equation}
Here, $\U_{h}$ is the DNS velocity, which quickly loses the spatial symmetry and thus violates the SSIT, as reported by Qin \& Liao~\cite{Qin2025PoF}.   

Each component of $\U_0$ contains one trigonometric factor per coordinate. Translating two coordinates by half a period reverses two signs, leaving their product unchanged. The force also remains unchanged. Thus the translations $g_{i} \X= Q_{g_{i}} \X+\bm c_{i}\pmod 1$ with
\[
 \bm c_{i}\in\left\{(0,0,0)\T,\tfrac12(1,1,0)\T,\tfrac12(1,0,1)\T,\tfrac12(0,1,1)\T\right\}, \;\; Q_{g_{i}} = I, \;\;  1\leq i\leq 4 
\]
 form a second symmetry group $G_4=\{g_{1},g_{2}, g_{3}, g_{4}  \}$.  According to Theorem~1, we have the lower bound 
\begin{equation}\label{BG4}
B_{G_{4}} = \left(\frac{1}{8}\sum_{g_{i}\in G_{4}} \rms{\U_{h} -\mathcal S_{g_{i}} \U_{h}}^{2} \right)^{1/2}. 
\end{equation}
 
 Inversion commutes with these translations modulo one,  giving 
 \[ G_8=G_{4}\cup g G_{4}= \{g_{1},g_{2}, g_{3}, g_{4}, g_{5},g_{6}, g_{7}, g_{8}\},\]  
 where $ g G_{4}=\{ g_{5},g_{6}, g_{7}, g_{8}\}$ corresponds to  
the translations $g_{i} \X= g_{i-4} g_{0} \X =Q_{g_{i}}\X + \bm c_{i} \pmod 1$ with
\[
 \bm c_{i} \in\left\{(1,1,1)\T,\tfrac12(1,1,2)\T,\tfrac12(1,2,1)\T,\tfrac12(2,1,1)\T\right\},  \;\;  Q_{g_{i}} = -I, \;\; 5\leq i\leq 8.
\]
According to Theorem~1, we have the lower bound 
\begin{equation}\label{BG8}
B_{G_{8}} = \left(\frac{1}{16}\sum_{g_{i}\in G_{8}} \rms{\U_{h} -\mathcal S_{g_{i}} \U_{h}}^{2} \right)^{1/2}. 
\end{equation}

\begin{figure}[tb]
 \centering
 \makebox[\linewidth][c]{%
 \begin{subfigure}[b]{.325\linewidth}
  \centering\includegraphics[width=\linewidth,trim=7bp 4bp 57bp 58bp,clip]{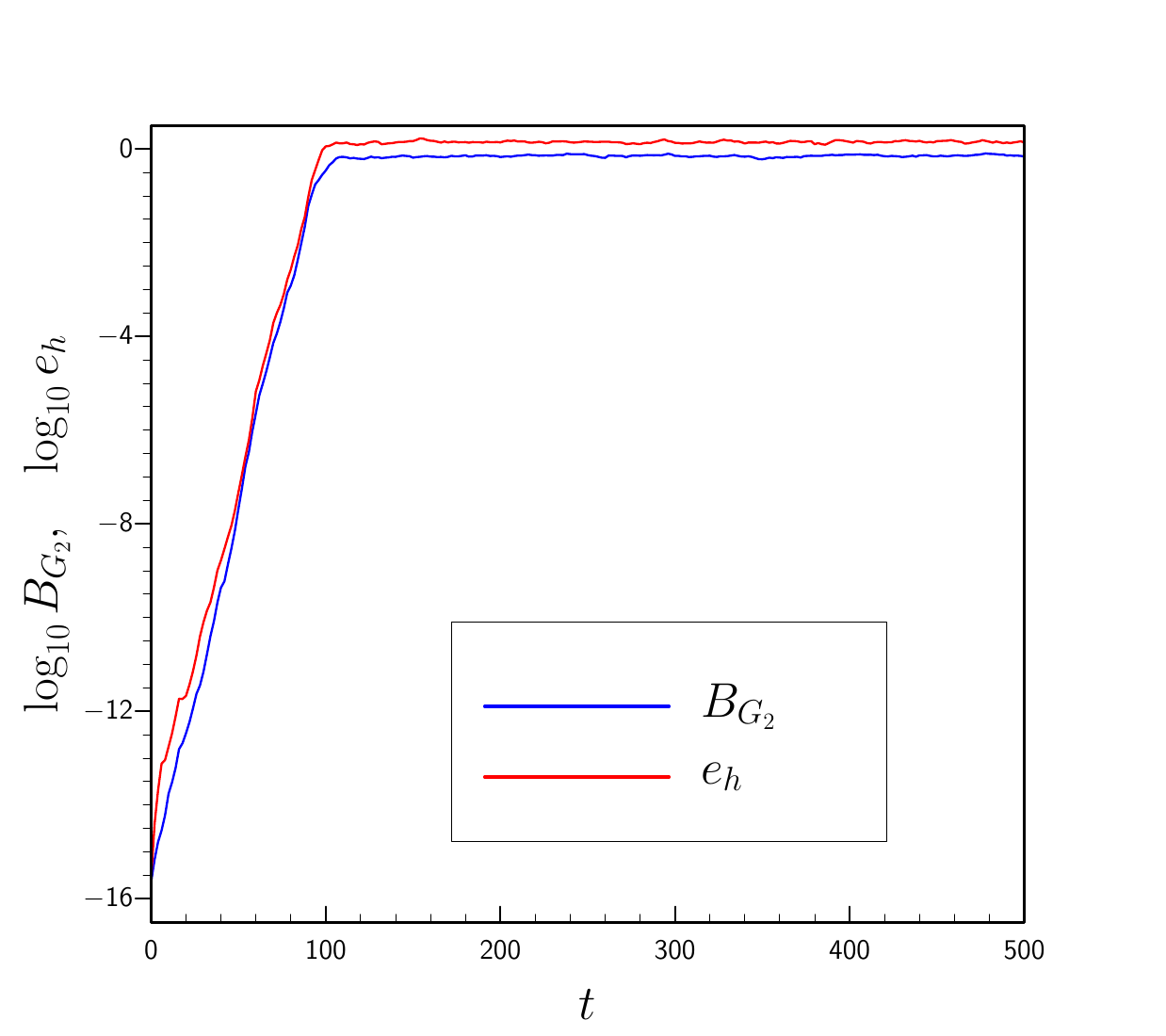}
  \caption{}\label{fig:G2}
 \end{subfigure}\hspace{.012\linewidth}%
 \begin{subfigure}[b]{.325\linewidth}
  \centering\includegraphics[width=\linewidth,trim=7bp 4bp 57bp 58bp,clip]{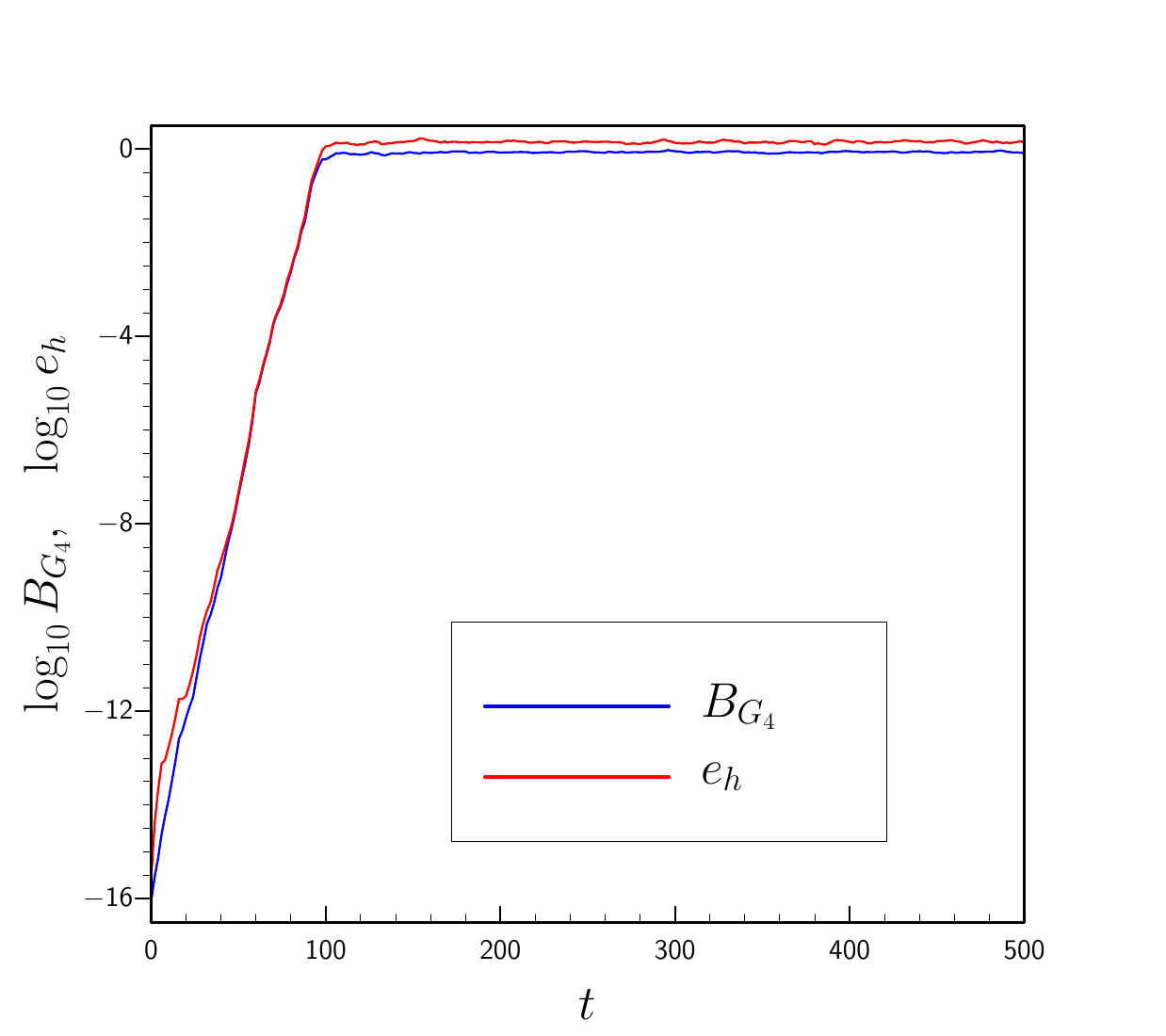}
  \caption{}\label{fig:G4}
 \end{subfigure}\hspace{.012\linewidth}%
 \begin{subfigure}[b]{.325\linewidth}
  \centering\includegraphics[width=\linewidth,trim=7bp 4bp 57bp 58bp,clip]{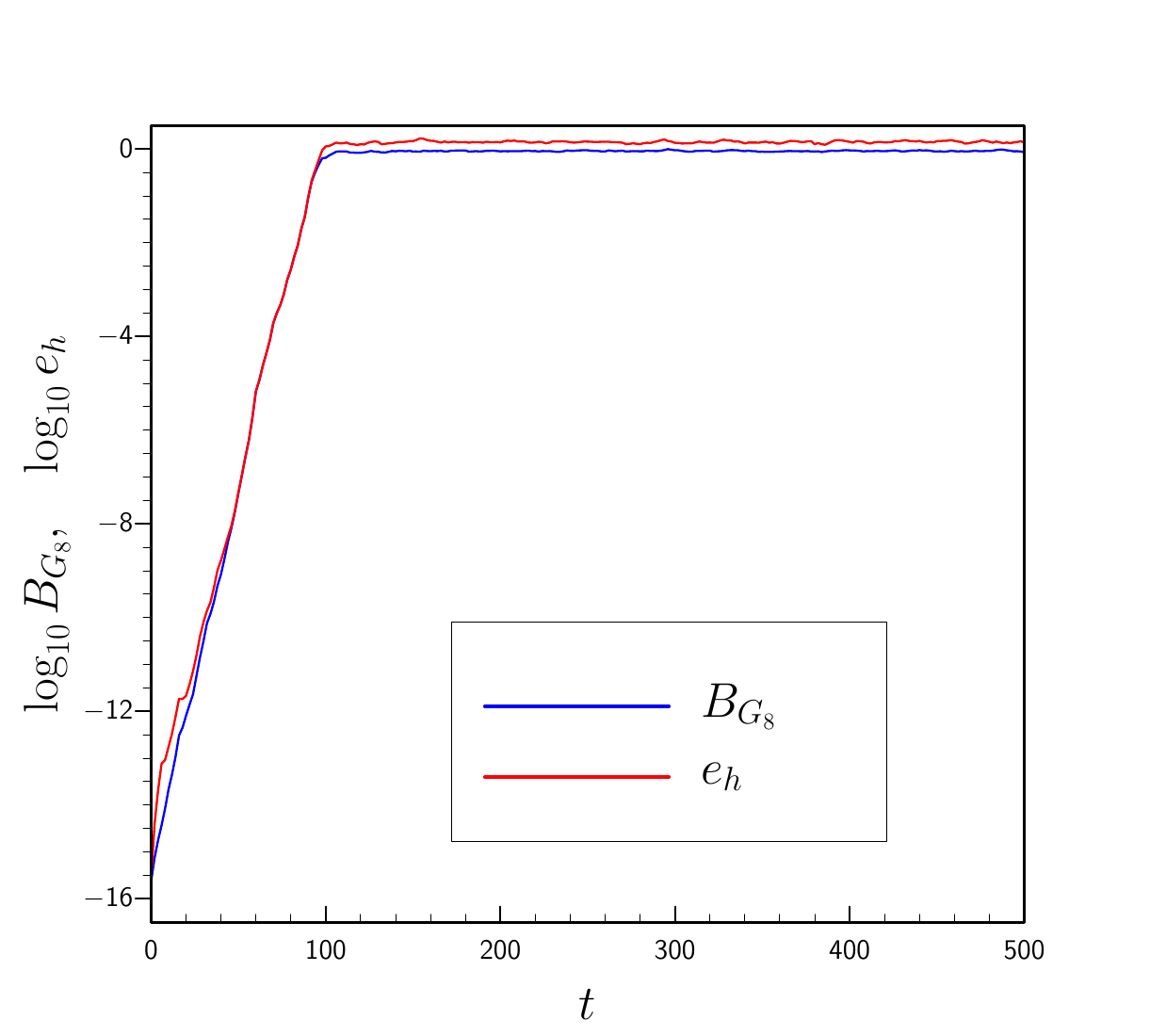}
  \caption{}\label{fig:G8}
 \end{subfigure}}%
 \caption{Time histories of the lower bounds (blue) and the velocity error $\eh$ (red).
 From left to right, (a) $\BG{2}$, (b) $\BG{4}$ and (c) $\BG{8}$.}
 \label{fig:bounds}
\end{figure}

\begin{figure}[tb]
 \centering
 \includegraphics[width=.9\linewidth]{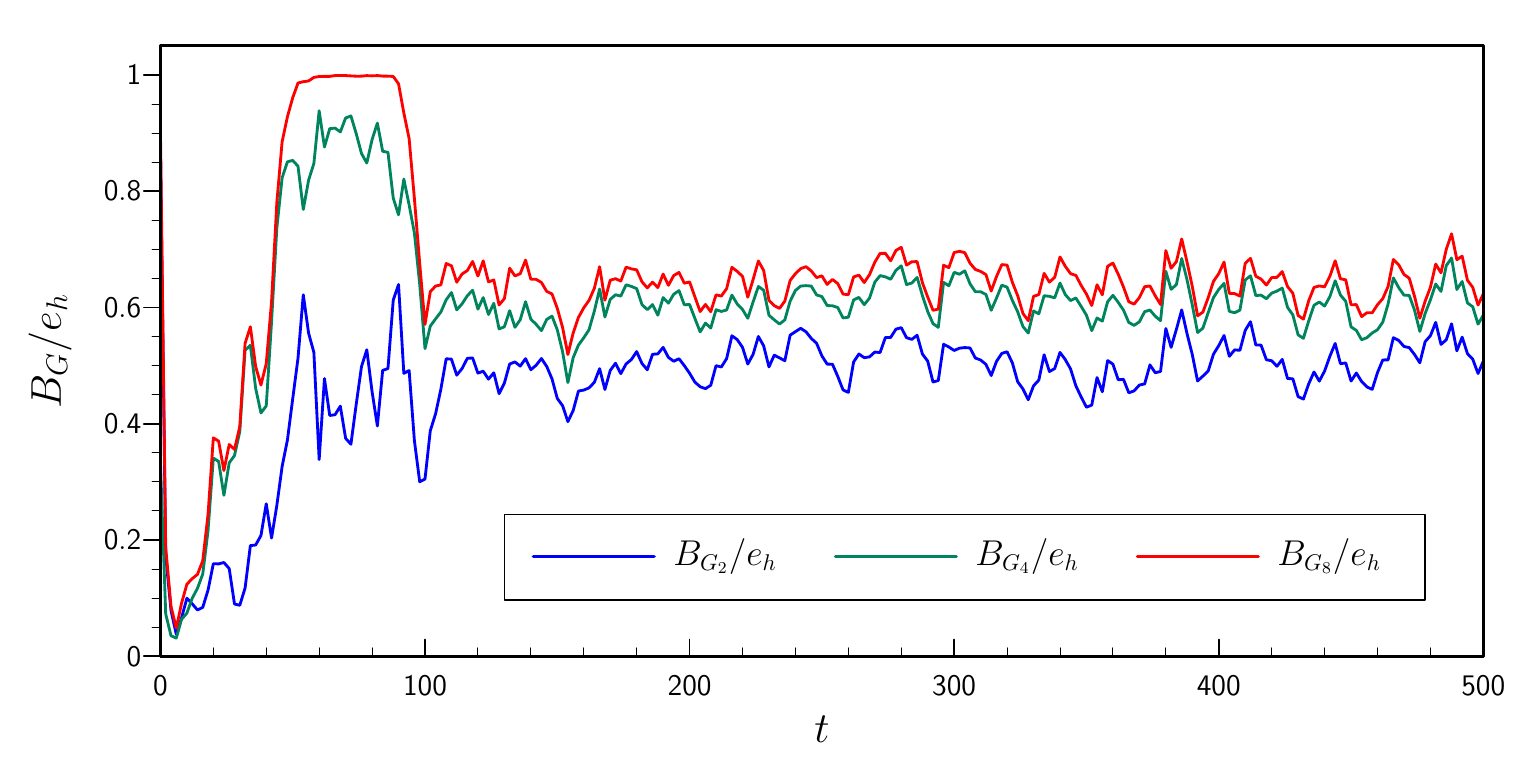}
 \caption{Time histories of $\BG{2}/\eh$ (blue), $\BG{4}/\eh$ (green) and $\BG{8}/\eh$ (red).}
 \label{fig:ratios}
\end{figure}

Note that $\U$ is unknown for NS turbulence.  Qin \& Liao \cite{Qin2025PoF} solved the above-mentioned three-dimensional NS turbulent flow by clean numerical simulation (CNS)~\cite{Liao2009TellusA, Liao2023Book}.  Unlike DNS, CNS can greatly reduce numerical noises  to an arbitrarily low  level  by means of multiple precision with large enough number of significant digits  and high enough order algorithms in time and space  so that round-off error and truncation-error are negligible in the whole duration of simulation.   Different from DNS,  CNS result always maintains the same spatial symmetry of the initial flow in the whole duration $t\in [0,500]$ and thus complies with SSIT, as shown in \cite{Qin2025PoF}, indicating that the random numerical noises of the CNS indeed do not increase to a macro-level.  In addition,   Qin \& Liao \cite{Qin2025PoF} compared two CNS results, one by a 40th-order Taylor approximation in time using the multiple precision data with 100 significant digits, another by a 45th-order Taylor approximation in time using data with 105 significant digits, but the spatiotemporal trajectories given by these two CNS results agree very well in the whole duration of time $t \in [0,500]$, indicating the convergence of the CNS results.  So, it is reasonable to regard the CNS result $\U_{\mathrm{CNS}}$ to be an accurate approximation of the exact solution $\U$.  Based on this fact, we replace the numerical error $e_{h} = \rms{\U-\U_{h}}$ by  $e_{h} \approx \rms{\U_{\mathrm{CNS}}-\U_{h}}$.

Fig.~\ref{fig:bounds} shows that $B_{G_{2}}, B_{G_{4}}$ and $B_{G_{8}}$ closely track the error $e_{h}=\rms{\U_{\mathrm{CNS}}-\U_h}$ estimated using the CNS velocity $\U_{\mathrm{CNS}}$ as  the exact solution $\U$.  Especially, all of them correctly indicate the same time (t $\approx 100$, which correctly agrees  with the CNS result~\cite{Qin2025PoF}) when $e_{h}$ reaches macro-level level.

Define effectivity index
 \begin{equation}
 \eta_{G} = \frac{B_{G}}{e_{h}}, 
 \end{equation}
 which is the fraction of RMS velocity error  $e_{h} = \rms{\U -\U_{h}}$. 
   According to Corollary~2,  it holds
\begin{equation}
 \max(B_{G_2},B_{G_4})\le B_{G_8}\le e_h .
\end{equation}
Thus,
\begin{equation}
 \max\left(\eta_{G_{2}},\eta_{G_{4}}\right)\le \eta_{G_{8}}\le 1 .
\end{equation}
This is indeed true, as shown in Fig.~\ref{fig:ratios}.  So, this example totally complies with the Theorem~2 and and  
 Corollary~2, further indicating the correctness of Theorem~1 and Theorem~2.

\section{Conclusions and discussions}

In this paper, we prove a generalized spatial symmetry invariance theorem of three-dimensional deterministic incompressible NS equations with mixed periodic and wall boundary conditions and time-dependent external forcing.  This proof does not require the time analyticity of solution.  Thus, the generalized SSIT   can be used to verify the accuracy and correctness of spatiotemporal trajectory for DNS of NS turbulence in more general cases.  Besides,  under certain circumstances when the generalized SSIT holds, we give a lower bound $B_{G}$ of RMS velocity error $\rms{\U-\U_{h}}$ of DNS result $\U_{h}$, which can be used to rigorously estimate error magnitude without knowing exact solution $\U$ since $B_{G}$ is only dependent upon the DNS result  $\U_{h}$.  

Note that exact solution $\U$ of NS turbulence is unknown in general, thus it is impossible to estimate the RMS velocity error $\rms{\U-\U_{h}}$ of DNS result $\U_{h}$ in general cases.   However, under certain circumstances when the generalized SSIT (Theorem~1) holds, we can rigorously estimate the lower bound of its RMS velocity error $\rms{\U-\U_{h}}$ by means of Theorem~2.       

It should be emphasized that, unlike Kolmogorov's K41 law  about spectral energy~\cite{Kolmogorov1941, Monin1971, Frisch1995}, the generalized SSIT describes an interesting property of spatial symmetry of spatiotemporal trajectory at each moment of flow field.   Obviously, statistics of spatially symmetric turbulence should be different from those of  spatially asymmetric ones, as illustrated by Qin \& Liao~\cite{Qin2025PoF}.  So, the generalized SSIT provides us some  important information of NS turbulence and thus should be helpful to deepen our understanding about NS turbulence.         
  
It is an open question whether or not a lower bound (which should be dependent upon only numerical simulation $\U_{h}$ of NS turbulence) of the RMS velocity error $\rms{\U-\U_{h}}$  exists in general cases when the generalized SSIT does not hold.  

\section*{Acknowledgement}  This work is partly supported by National Natural Science Foundation of China ( NSFC) Innovative Research Group Project  (No. 12521002).

\end{document}